%% file: main.tex
\documentclass[a4paper,UKenglish,cleveref]{lipics-v2021}
\usepackage{booktabs}
\usepackage{xcolor}
\definecolor{cbic}{HTML}{561FAD}
\definecolor{pbic}{HTML}{C4A7F0}
\definecolor{pbicl}{HTML}{86D993}
\definecolor{pres}{HTML}{FDE68A}
\definecolor{lbic}{HTML}{6D28D9}
\definecolor{lgrn}{HTML}{15803D}
\definecolor{lres}{HTML}{B45309}
\definecolor{prb}{HTML}{FBA04F}
\definecolor{pbr}{HTML}{5EEAD4}
\newcommand{\ours}[1]{#1}
\hideLIPIcs
\nolinenumbers

\newcommand{\nnz}{\mathrm{nnz}}
\newcommand{\etal}{\emph{et al.}}
\newcommand{\edge}[2]{\langle #1,#2\rangle}

\title{Multiplying Boolean Matrices on the GPU with Bicliques}
\titlerunning{Multiplying Boolean Matrices on the GPU with Bicliques}
\author{Francesco Tosoni}{\mbox{}}{}{https://orcid.org/0000-0001-8457-3866}{}
\authorrunning{F. Tosoni}
\Copyright{Francesco Tosoni}

\EventEditors{}\EventNoEds{0}\EventLongTitle{}\EventShortTitle{}\EventAcronym{}\EventYear{2026}
\EventDate{}\EventLocation{}\EventLogo{}\SeriesVolume{}\ArticleNo{}

\begin{document}
\hypersetup{pdfsubject={}}
\maketitle

\begin{abstract}
In a large graph, many vertices often point to the same neighbours. These vertices and their common neighbours form a biclique, which can be stored as two short lists. Araya, Zagal, Hernández and Navarro multiply Boolean matrices directly in this form. We bring their method to the GPU, where we also find the bicliques. On four large web graphs, once the bicliques are found, squaring the adjacency matrix is 4.8 to 123 times faster than with the same GPU code without bicliques.
\end{abstract}

\section{Introduction}
\label{sec:intro}
Many graph problems reduce to products of Boolean adjacency matrices. In a graph database, for example, the join of two edge labels is the product of their matrices~\cite[\S5.4.1]{hogan_kg_book}, and regular path queries (RPQs) can be evaluated with sums, products and closures of such matrices~\cite{rpq-k2tree-vldbj}. Such matrices are large and sparse, and are usually stored by rows (CSR, compressed sparse row)~\cite{2009_bell_garland_spmv} or by columns (CSC, compressed sparse column)~\cite[\S11.1.1]{golub-van-loan-matrix-book}, and both their size and the time of a product tend to grow with the number of edges.

Compressed matrix formats reduce the space~\cite[\S9]{navarro_book}. Some also support matrix--vector products directly on the compressed matrix; the number of operations is proportional to the compressed size. The memory and operations of a kernel are then known before it is launched and, since less data moves, energy can drop as well~\cite{greener,c5}. Navarro's recent survey~\cite{friendly-compr-linalg-navarro} calls this \emph{computation-friendly compression} and organises it by the redundancy that each format exploits.

One source of redundancy is the \emph{biclique}: a set of rows that all have nonzeros in the same set of columns. If it has $s$ rows and $d$ columns, it covers $s\,d$ edges with $s+d$ vertex identifiers. Hernández and Navarro~\cite{hernandez-navarro-2014} extract bicliques from large web and social graphs; Francisco \etal~\cite{francisco2022friendly} use them to speed up the matrix--vector product, and Araya \etal~\cite{compr-mm-bicliques} use them to speed up the product of two Boolean matrices, whose output is again a set of bicliques plus a residual. They report that their CPU code~\cite{araya-code} is up to $290$ times faster than a CSR/CSC baseline, and name parallel and GPU implementations as future work.

Our algorithm engineering~\cite{sanders-ae-2009} case study follows this direction. The representation and the decomposition of the product follow~\cite{compr-mm-bicliques}. Our contributions are the following.
\begin{itemize}
\item \emph{Design.} A formulation in which every term of the biclique product is a Boolean product of sparse matrices, and the matrix--vector product is two sparse products (\cref{sec:method}).
\item \emph{Implementation.} A GPU extractor for the bicliques, and one GPU routine for the Boolean product of two sparse matrices, which we call five times, once for each Boolean product of the biclique algorithm; it adapts to rows of very different sizes (\cref{sec:gpu}).
\item \emph{Experiments.} An evaluation on eight graphs of up to $1.2$ billion edges, with every row of the output checked (\cref{sec:exp}). The baselines for the square of a matrix are cuSPARSE~\cite{nvidia2026cusparse}, expand--sort--compress~\cite{bell-esc-2012} and SPbLA~\cite{spbla}; to isolate the effect of the bicliques, we also call our own Boolean product once on the uncompressed matrix (the \emph{single product}). Our output is a set of bicliques plus a residual, while the other methods return a Boolean matrix in CSR, so we also measure the time to convert it to that format (\cref{sec:tocsr}). For the matrix--vector product, we also compare with a GPU engine for grammar-compressed matrices~\cite{c5}. All the products run on one NVIDIA H100.
\end{itemize}

\section{Preliminaries}
\label{sec:prelim}
\begin{figure}[t]
\centering
\includegraphics{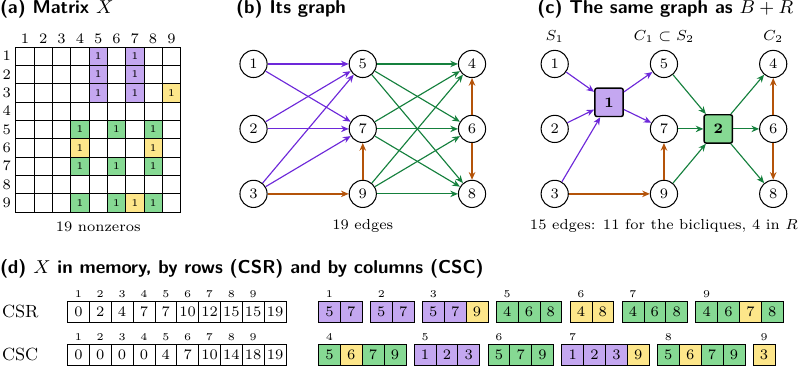}
\caption{The running example. Violet: biclique 1. Green: biclique 2. Yellow, with brown arrows: the residual $R$. Each square in (c) is a biclique: it replaces all the edges from $S_b$ to $C_b$. In (d), each matrix has an array of offsets (white) and an array of lists. The small numbers are the rows (in CSR) or the columns (in CSC), above the first cell of their list; an empty row has no list. An offset is the number of nonzeros before a list, and the last one is the total, $19$.}
\label{fig:method}
\end{figure}

\subparagraph*{Boolean matrices and their products.}
Let $X$ be the $n\times n$ Boolean adjacency matrix of a directed graph. A nonzero in row $i$ and column $j$ is the edge $\edge ij$, and $\nnz(X)$ is the number of nonzeros. CSR stores each row as the list of its column identifiers: one array has all the lists, and a second one has the \emph{offset} where each list starts. A general sparse matrix also needs a third array, with the value of each nonzero; a Boolean one does not, since every value is one, and we call this format \emph{Boolean CSR}. The matrix of \cref{fig:method}a is our running example, and \cref{fig:method}d shows its two arrays: the list of row $3$ has offset $4$ and the next one has offset $7$, so row $3$ has $7-4=3$ nonzeros, in the columns $\{5,7,9\}$. CSC does the same by columns and is the CSR format of the transpose $X^T$: the list for column $7$ has rows $\{1,2,3,9\}$.

When both matrices are stored by rows, a Boolean product is computed one row at a time. The columns in a row of the first matrix tell which rows of the second one to read, and the result is the union of their lists. For example, row $3$ of $X$ has the columns $\{5,7,9\}$, so row $3$ of $X^2=X\,X$ is the union of the rows $\{5,7,9\}$ of $X$. These have $10$ nonzeros in all, but only $4$ different columns, $\{4,6,7,8\}$: the others are duplicates. This is the row-wise scheme of Gustavson~\cite{gustavson-1978}. Each entry $(i,j)$ of the product could also be computed on its own, as the intersection of row $i$ of the first matrix with column $j$ of the second, which is nonempty if and only if the entry is one. That, however, takes one intersection for each of the $n^2$ entries, and most of them are empty; the row-wise scheme reads only the lists that contribute to the output. We measure the cost of a product by the \emph{nonzeros read}, duplicates included, which can be many more than those in the input and output. Libraries such as cuSPARSE~\cite{nvidia2026cusparse} call the product of two sparse matrices SpGEMM (sparse general matrix--matrix multiplication, where \emph{general} means without a special structure such as symmetry, whatever the values), and the product of a sparse matrix and a dense vector SpMV (sparse matrix--vector multiplication).

\subparagraph*{Bicliques.}
A biclique $b$ of $X$ is a pair of sets $S_b\times C_b$ such that every row in $S_b$ has a nonzero in every column in $C_b$. The letters stand for \emph{sources} and \emph{centres}~\cite{hernandez-navarro-2014}. In the example of \cref{fig:method}, the vertices $\{1,2,3\}$ all point to $\{5,7\}$: this is the biclique $S_1\times C_1$ with $S_1=\{1,2,3\}$ and $C_1=\{5,7\}$ (violet). The second one is $S_2\times C_2$ with $S_2=\{5,7,9\}$ and $C_2=\{4,6,8\}$ (green). The rows and the columns of a biclique can be anywhere in the matrix: they need not be contiguous. We write $X = B + R$, where $B$ is the union of the bicliques and $R$, the \emph{residual}, contains the other edges: here $\edge39$, $\edge64$, $\edge68$ and $\edge97$ (yellow). Between Boolean matrices, $+$ is the logical OR: an edge of $X$ is in $B$ or in $R$, and never in both.

A biclique works like an extra vertex between $S_b$ and $C_b$, the squares of \cref{fig:method}c: the rows of $S_b$ point to it, and it points to the columns of $C_b$. Its $|S_b|\cdot|C_b|$ edges become $|S_b|+|C_b|$. The \emph{compression ratio} is the size after over the size before,
\[
\frac{\sum_b\,(|S_b|+|C_b|)+\nnz(R)}{\nnz(X)} ,
\]
and lower is better. In the example, it is $(5+6+4)/19 = 79\%$; \cref{tab:datasets} has the ratio of our graphs. Araya \etal~\cite{compr-mm-bicliques} report its complement to $100\%$.

\subparagraph*{Scope and non-goals.}
The matrices are static and known in advance, so we compress each one once and multiply by it many times; the vectors are not known in advance. $X$ is Boolean; in $Xx$, the vector $x$ is real, and our kernels use 32-bit floating point (FP32). Edges added or removed after the compression, matrices with arbitrary values, and matrices larger than the memory of one GPU are out of scope.

\begin{figure}[t]
\centering
\includegraphics{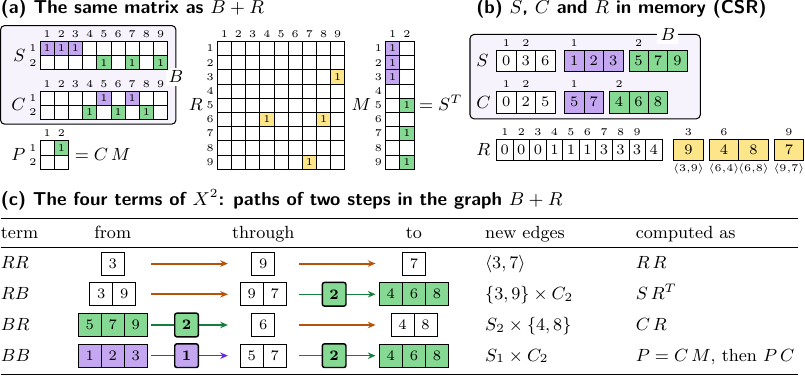}
\caption{The running example as $B+R$, with the colours of \cref{fig:method}. In (a), the rows of $S$, $C$ and $P$ and the columns of $M$ and $P$ are bicliques; all the others are vertices. In (a) and (b), the box $B$ holds $S$ and $C$, which together store the bicliques. In (b), $S$, $C$ and $R$ are in CSR, as $X$ in \cref{fig:method}d: the small numbers are the bicliques (in $S$ and $C$) or the rows (in $R$), and below each nonzero of $R$ is its edge, $\edge{\text{row}}{\text{column}}$. In all, the three matrices have $6+5+4=15$ nonzeros. In (c), a step through a square uses a biclique, and a step without a square uses an edge of $R$.}
\label{fig:format}
\end{figure}

\section{Algorithm}
\label{sec:method}
\subparagraph*{Representation.}
We store three matrices in CSR (\cref{fig:format}b): the residual $R$ and two Boolean matrices $S$ and $C$, with one row for each of the $q$ bicliques and $n$ columns, one for each vertex. Row $b$ of $S$ has its nonzeros in the columns $S_b$, and row $b$ of $C$ in the columns $C_b$, so their lists in CSR are exactly $S_b$ and $C_b$. In the example, $S$ and $C$ are $2\times 9$ matrices (\cref{fig:format}a). The first list of $S$ is $\{1,2,3\}$, and the first list of $C$ is $\{5,7\}$: together they are the violet biclique. \Cref{tab:notation} lists these matrices and two more needed for the products, $M$ and $P$, which are also in \cref{fig:format}a.

\begin{table}[t]
\centering\footnotesize\setlength{\tabcolsep}{4pt}
\caption{The matrices of this paper, for $n$ vertices and $q$ bicliques. The size is rows $\times$ columns. All matrices except $B$ are stored by row, with an array of offsets and an array of lists. $M$ and $P$ are computed from $S$ and $C$. The example is one list of each matrix, from \cref{fig:method}.}
\label{tab:notation}
\begin{tabular}{@{}llllll@{}}
\toprule
matrix & size & stands for & one list per & the list contains & example \\
\midrule
$X$ & $n\times n$ & input matrix & row & its columns & list $3$: $\{5,7,9\}$ \\
$R$ & $n\times n$ & \emph{residual} & row & its columns that are in no biclique & list $3$: $\{9\}$ \\
$B$ & $n\times n$ & \emph{bicliques} & \multicolumn{3}{@{\hspace{4pt}}l@{}}{(no arrays of its own: it is stored as $S$ and $C$)} \\
$S$ & $q\times n$ & \emph{sources} & biclique $b$ & the rows $S_b$ & list $1$: $\{1,2,3\}$ \\
$C$ & $q\times n$ & \emph{centres} & biclique $b$ & the columns $C_b$ & list $1$: $\{5,7\}$ \\
$M=S^T$ & $n\times q$ & \emph{marks} & row $i$ & the bicliques $b$ with $i\in S_b$ & list $3$: $\{1\}$ \\
$P=CM$ & $q\times q$ & \emph{pairs} & biclique $b$ & the bicliques $b'$ with $C_b\cap S_{b'}\neq\emptyset$ & list $1$: $\{2\}$ \\
\bottomrule
\end{tabular}
\end{table}

By definition, an edge could belong to several bicliques~\cite{compr-mm-bicliques}. In practice, it never does, with our extractor or with that of Araya \etal~\cite{compr-mm-bicliques,araya-code}. Both search for bicliques in several passes. Within a group of similar rows, a row joins at most one biclique, and the edges of a biclique are deleted from the graph as soon as it is found, so no later biclique can contain them; $R$ is what remains at the end. Hence each edge is either in exactly one biclique or in $R$, and $\sum_b |S_b|\cdot|C_b| + \nnz(R) = \nnz(X)$, which holds on all our graphs. The matrix--vector product below relies on this; the Boolean product does not.

\begin{figure}[t]
\centering
\includegraphics{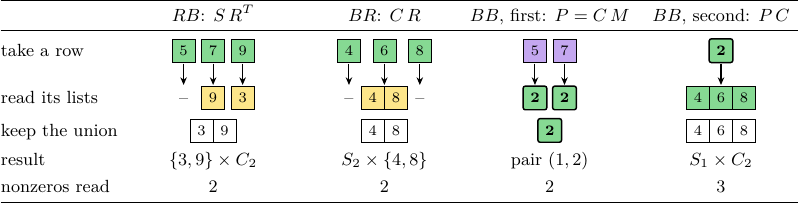}
\caption{The terms $RB$, $BR$ and $BB$ in the running example, as Boolean products. Rounded squares are bicliques, the others are vertices, and a dash is an empty list. $RB$ and $BR$ are shown for biclique $2$, and $BB$ for biclique $1$; the other rows give nothing.}
\label{fig:products}
\end{figure}

\subparagraph*{Boolean product.}
Let $X=B_X+R_X$ and $Y=B_Y+R_Y$ be two matrices, each compressed with its own bicliques. As in~\cite{compr-mm-bicliques},
\[
XY \;=\; R_XR_Y + R_XB_Y + B_XR_Y + B_XB_Y ,
\]
where in each term the left factor comes from $X$ and the right one from $Y$. With the matrices of \cref{tab:notation}, one set for $X$ and one for $Y$, each term is computed with Boolean products of sparse matrices, which we explain below:
\begin{align*}
R_XB_Y:&\quad S_Y R_X^T, & B_XR_Y:&\quad C_X R_Y, \\
B_XB_Y:&\quad P\,C_Y \;\text{ with }\; P=C_X M_Y, & R_XR_Y:&\quad R_X R_Y .
\end{align*}
In our experiments $Y=X$, so we drop the subscripts:
\[
X^2 \;=\; RR + RB + BR + BB .
\]
$RR$ is a product of CSR matrices. Each of the other three terms gives at most one output biclique for each input biclique $b$. On the right is the one of the example, shown in \cref{fig:products}:
\begin{align*}
RB:&\quad \{i : \edge iv\in R \text{ for some } v\in S_b\}\times C_b, && \{3,9\}\times C_2, \\
BR:&\quad S_b\times \{j : \edge vj\in R \text{ for some } v\in C_b\}, && S_2\times \{4,8\}, \\
BB:&\quad S_b\times \textstyle\bigcup\,\{C_{b'} : C_b\cap S_{b'}\neq\emptyset\}, && S_1\times C_2.
\end{align*}
The output is again a set of bicliques plus a CSR matrix, and can be the input to another Boolean product. An edge of $X^2$ may appear in several of these bicliques, and in $RR$ as well: in the example, $\edge34$ comes from both $RB$ and $BB$.

Let $M=S^T$: row $i$ of $M$ lists the bicliques $b$ with $i$ in $S_b$ (the \emph{marks} table of~\cite{compr-mm-bicliques}). $M$ is $S$ in CSC, and $R^T$ is $R$ in CSC. The sets above are the rows of the Boolean products given for $XY$, where $P$ is an intermediate matrix that lists \emph{pairs} of bicliques; with $Y=X$, they become
\begin{align*}
RB:&\quad S\,R^T, & BR:&\quad C\,R, & BB:&\quad P\,C \;\text{ with }\; P=C\,M, & RR:&\quad R\,R .
\end{align*}
\Cref{fig:products} follows these products step by step. In the graph $B+R$ (\cref{fig:method}c), an edge of $X^2$ is a path of two steps, and each step uses either an edge of $R$ or a biclique (\cref{fig:format}c):
\begin{itemize}
\item $RR$: $\edge39$ and $\edge97$ are both in $R$. The result is the edge $\edge37$.
\item $RB$: $\edge39$ and $\edge97$ are in $R$ and end in $S_2$. Hence all of $\{3,9\}$ reaches all of $C_2$.
\item $BR$: $\edge64$ and $\edge68$ are in $R$ and start in $C_2$. Hence all of $S_2$ reaches $\{4,8\}$.
\item $BB$: biclique $1$ leads to $\{5,7\}$, both in $S_2$. Hence all of $S_1$ reaches all of $C_2$.
\end{itemize}
The term $BB$ needs two products, the last two columns of \cref{fig:products}. The first one, $P=CM$, gives the pairs of bicliques $(b,b')$ that follow each other. In the example, it finds the pair $(1,2)$ twice, through $5$ and through $7$, and keeps it once, so the second product reads $C_2$ only once. In total, the CSR product reads $31$ nonzeros, and the biclique product reads $10$: one for $RR$, and the nine in \cref{fig:products}.

\begin{figure}[tb]
\centering
\includegraphics{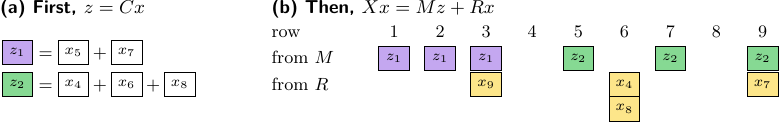}
\caption{The product $Xx$ in the running example. Each row of $Xx$ is the sum of its column in (b): for instance, row $3$ is $z_1+x_9$ and row $6$ is $x_4+x_8$. Rows $4$ and $8$ are zero.}
\label{fig:spmv}
\end{figure}

\subparagraph*{Matrix--vector product.}
Let now $x$ be a vector over the reals. Since $B$ and $R$ are disjoint, and so are the bicliques,
\[
Xx \;=\; Rx + M(Cx) \;=\; [\,R \mid M\,]\begin{bmatrix} x \\ Cx \end{bmatrix},
\]
where $[\,R\mid M\,]$ is the matrix with the columns of $R$ followed by those of $M$, and the vector is $x$ followed by $Cx$. \Cref{fig:spmv} shows the product on the example, with $z=Cx$: the sum $z_1=x_5+x_7$ is computed once and reused for rows $\{1,2,3\}$; row $3$ also adds $x_9$, from $R$, and row $6$ has only edges in $R$. This is the biclique algorithm of Francisco \etal~\cite{francisco2022friendly}, which loops over the bicliques; here it becomes two SpMV operations, so any GPU library with SpMV can run it. The total number of nonzeros is $\nnz(R)+\sum_b(|S_b|+|C_b|)$ instead of $\nnz(X)$.

\section{GPU implementation}
\label{sec:gpu}
Both steps run on the GPU: first we extract the bicliques, once for each matrix, and then we compute the products. Our codebase is in C++ and CUDA.

\begin{figure}[t]
\centering
\includegraphics{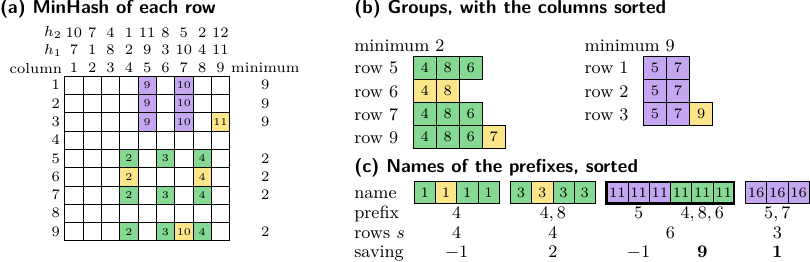}
\caption{One pass of the extraction in the running example. For simplicity, the two hashes of column $j$ are $h_1(j) = 7j \bmod 13$, for the MinHash, and $h_2(j) = 10j \bmod 13$, for the names of the prefixes. (a) The matrix of \cref{fig:method}a, with $h_1$ of its column in each nonzero. (b) The rows with the same minimum, with the columns sorted by decreasing frequency; the edges in yellow stay in $R$. (c) The name of each prefix in (b), once per row; the savings of the two bicliques are in bold. The thick frame marks two prefixes with the same name.}
\label{fig:extract}
\end{figure}

\subparagraph*{Extraction of the bicliques.}
The GPU extractor follows the idea of Hernández and Navarro~\cite{hernandez-navarro-2014}, using sorts and prefix sums instead of prefix trees. It works in passes, and \cref{fig:extract} shows one. First, every column $j$ gets a hash $h_1(j)$, a pseudorandom number that depends only on the column and is thus the same in all the rows. The smallest $h_1$ in a row is its MinHash~\cite{broder-minhash-1997}, which similar rows are likely to share~\cite[\S19.6]{ir_book}; sorting the rows by MinHash groups them. In each group, we sort each row's columns by decreasing frequency and leave out those that appear only once. Every prefix of a row could be the columns of a biclique; its name is the sum of a second hash $h_2$ of its columns, such as $h_2(4)+h_2(8)+h_2(6)=1+2+8=11$ for the prefix $4,8,6$. Sorting the names puts equal prefixes next to each other, and so counts the $s$ rows of the group that share each prefix of length $d$. Each row picks the prefix with the largest saving $s\,d-s-d$, and the rows that pick the same name form a \emph{candidate} biclique. The example has three candidates: rows $\{1,2,3\}$ pick the prefix $5,7$, which saves one identifier (since $3\cdot 2-3-2=1$), rows $\{5,7,9\}$ pick $4,8,6$, and row $6$ picks $4,8$.

Then we filter the candidates, for two reasons. First, two different prefixes can have the same name. In the example, this happens to $4,8,6$ and $5$ (thick frame in \cref{fig:extract}c): they are counted together, so $s$ is $6$ instead of $3$, and $4,8,6$ seems to save nine identifiers ($6\cdot 3-6-3$) instead of three ($3\cdot 3-3-3$). Here this does no harm, because rows $\{1,2,3\}$ prefer $5,7$; in general, the rows of a candidate could have different columns. Second, the saving of a prefix counts all the rows that have it, but some of them may then pick another prefix. In the example, four rows have $4,8$, which seems to save two identifiers ($4\cdot 2-4-2$); however, rows $\{5,7,9\}$ pick $4,8,6$, and row $6$ is left alone with $4,8$. With a single row, the biclique would take one identifier more than the edges it replaces ($1\cdot 2-1-2=-1$). Hence we keep a candidate only if its rows really share the same columns, and if it still saves at least $\tau$ identifiers when we count only these rows. In the example, two candidates remain, which are the bicliques of \cref{fig:method}; the edges of row $6$ stay in $R$. We remove the edges of the bicliques from the matrix, and the next pass changes $h_1$, so that the rows form other groups; we stop after $20$ passes, or when a pass saves fewer than $0.001\cdot\nnz(X)$ identifiers. The threshold is $\tau=8$, because many tiny bicliques can slow down the products; only in the example, we set $\tau=1$, so that every biclique that saves at least one identifier is extracted, and no nontrivial biclique (i.e., with at least two rows and two columns) is left in $R$. We chose $\tau$ from $\{1,8,32,128\}$ on the same graphs used in the experiments, and then checked it on two other graphs from the Laboratory for Web Algorithmics~\cite{webgraph,layered_label_prop}, eu-2015-host and hollywood-2011 ($387$ and $229$ million edges). There, $\tau=1$ is the best value for $X^2$: compared with $\tau=8$, the product is $13\%$ faster on eu-2015-host and equally fast on hollywood-2011, and the compression ratio is slightly lower ($24.8\%$ against $25.5\%$, and $61.8\%$ against $62.2\%$). For $Xx$ it is $8\%$ and $1\%$ slower. Larger values of $\tau$ make $X^2$ up to $45\%$ slower. We keep $\tau=8$ in all the experiments.

The two hashes have different jobs: $h_1$ only has to order the columns of a row, while $h_2$ must make it unlikely that two different prefixes have the same name. Our code computes them with two common functions, which scramble the bits of an integer with a few shifts, XORs and multiplications:
\begin{itemize}
\item $h_1$: the last step of MurmurHash3~\cite{murmurhash3}, on $32$ bits. It hashes each column XOR a seed, which changes at each pass.
\item $h_2$: SplitMix64~\cite{steele-splitmix-2014,splitmix64}, on $64$ bits. It hashes each column together with its group, and not the column alone as in the example, so that equal prefixes of different groups have different names.
\end{itemize}

\begin{figure}[tb]
\centering
\includegraphics{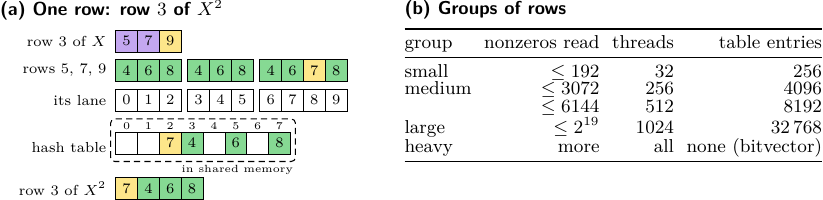}
\caption{(a) Row $3$ of $X^2$ in the example of \cref{fig:method}, from the CSR matrix. The colours correspond to the edges: the green list appears three times, and the bicliques avoid this repetition. Here the hash table has $8$ entries, numbered above it; each column goes to the entry given by its hash, and the row is written in the order of the table, so its columns are not sorted. (b) How a row is computed, based on the nonzeros it must read: the threads that share it, and the size of its hash table. The table of large rows fits within the H100's shared memory.}
\label{fig:pipeline}
\end{figure}

\subparagraph*{Boolean product: how to compute a row.}
\Cref{sec:method} reduces $X^2$ to five Boolean products of sparse matrices without values: $SR^T$, $CR$, $CM$, $PC$ and $RR$. We compute all five with the same routine, called five times on different matrices; the \emph{single product} baseline (\cref{sec:setup}) calls it only once, directly on the input matrix, for $X\cdot X$ without bicliques. The routine launches a few CUDA kernels, one for each group of rows (\cref{fig:pipeline}b), and they are the same in all five calls. The routine follows the row-wise scheme of \cref{sec:prelim}: to compute a row of the output, we \emph{merge} some rows of the second matrix. On the matrix, this is the OR of the rows; in CSR, it is the union of their lists of column identifiers, where a column that occurs in several lists is a \emph{duplicate} and must be written only once. A warp (32 threads, or \emph{lanes}, that run together) takes up to 32 of these lists at a time, and treats them as a single long list, without sorting or copying them: the prefix sums of their lengths tell where each list starts. The nonzeros of the long list go to the lanes in round-robin order: the one at position $p$ goes to lane $p \bmod 32$, where positions and lanes are numbered from $0$. Hence the lanes share the nonzeros evenly, even when the lists have very different lengths. \Cref{fig:pipeline}a shows row $3$ of $X^2$ in the example, computed from the CSR matrix: $10$ lanes read the lists of $\{5,7,9\}$, which have $3$, $3$ and $4$ nonzeros and thus start at positions $0$, $3$ and $6$. For instance, lane $4$ reads the second nonzero of the second list. The row has a hash table in shared memory, separate from the lists. Each lane inserts the column of its nonzero in the hash table of the row being computed, at the entry given by a hash of the column (or, if that entry holds another column, at the next free one), with an atomic compare-and-swap; a column that is already in the table is not inserted again, so the duplicates are dropped. Once the table holds the whole row, the row reserves its place in the output with one atomic addition and writes its columns. There is no symbolic phase to count the output first, and neither the rows nor the columns within a row are sorted. The length of a row is known only once its lists are merged, so a row may be ready and find no room left in the output space. These rows are set aside: when the rows already written have been used, another pass computes the missing ones again and writes them in the same space.

\subparagraph*{Boolean product: how to handle rows of different sizes.}
Some rows read many more nonzeros than others: when we compute $X^2$ from the CSR matrix of indochina-2004, half of the rows read at most $161$ nonzeros, but one reads $48$ million. We first count the nonzeros that each row reads, and group the rows accordingly (\cref{fig:pipeline}b). Small rows take one warp each, and larger ones share a table among more warps. If a large row overflows its table, we repeat it in up to 32 slices, each with a part of the columns; if these are not enough either, we compute the row as a heavy one. A heavy row $i$ uses two bitvectors in device memory: $V_i$, with one bit per column, where $V_i[j]=1$ if and only if column $j$ is in the row, and $W_i$, with one bit per 32-bit word of $V_i$, where $W_i[k]=1$ if and only if the $k$-th word of $V_i$ is nonzero. All GPU threads share the nonzeros to read evenly and set their bits in $V_i$ and $W_i$. To write the row, and then to clear $V_i$ for the next heavy row, we visit only the words marked in $W_i$, instead of all the words of $V_i$.

\subparagraph*{Matrix--vector product.}
We store $[\,R\mid M\,]$ as one CSR matrix. The residual and the second half of the biclique product then run in a single cuSPARSE SpMV, after a first one that computes $Cx$.

\section{Experiments}
\label{sec:exp}

\subsection{Datasets}
\label{sec:datasets}
\Cref{tab:datasets} lists the graphs. Seven come from the Laboratory for Web Algorithmics~\cite{webgraph,layered_label_prop}: five web crawls, a social network (ljournal-2008) and the links of the English Wikipedia (enwiki-2013). Three of the crawls (cnr-2000-hc, indochina-2004, arabic-2005) are also used in~\cite{compr-mm-bicliques}, where the second one is listed as indochina-2011. The eighth graph, swh-p3k, is the graph of software artefacts (files, directories, commits, \dots) of popular Python repositories in the Software Heritage archive~\cite{swh_dag_2019,swh-p3k}, whose graph is known to compress well~\cite{Boldi2020GraphCompression}.

\begin{table}[t]
\centering\footnotesize\setlength{\tabcolsep}{3.6pt}
\caption{Graphs and bicliques. \emph{CPU} and \emph{GPU} are the two extractors. \emph{CPU}: the extractor of~\cite{compr-mm-bicliques,araya-code}, on one CPU thread of the GB10 machine. \emph{GPU}: ours, timed on the GB10 and on the H100. \emph{Compression ratio}: compressed size over original size; lower is better. The last two columns are the time of $X^2$ on the H100 with the bicliques of each extractor.}
\label{tab:datasets}
\begin{tabular}{@{}lrrrrrrrrr@{}}
\toprule
 & & & \multicolumn{2}{c}{compr.\ ratio (\%)} & \multicolumn{3}{c}{extraction (s)} & \multicolumn{2}{c}{$X^2$ on H100 (ms)} \\
\cmidrule(lr){4-5}\cmidrule(lr){6-8}\cmidrule(l){9-10}
graph & $n$ & $\nnz(X)$ & CPU & \ours{GPU} & CPU & \ours{GB10} & \ours{H100} & CPU & \ours{GPU} \\
\midrule
\input{tables/tab-datasets.tex} 
\bottomrule
\end{tabular}
\end{table}

\subsection{Setup}
\label{sec:setup}
The products run on one NVIDIA H100 with 94\,GiB of memory, driver 610.57.04 and CUDA~13.1. Unless stated otherwise, the bicliques are those of our \emph{GPU extractor}. We compare it with the \emph{CPU extractor}, the unchanged public code~\cite{araya-code} of Araya \etal~\cite{compr-mm-bicliques}. To time the two on the same machine, we also run ours on an NVIDIA GB10, a smaller GPU that shares $119$\,GiB of memory with its Arm processor. Our extractor gives the same bicliques in every run on the same GPU. The two GPUs give the same bicliques on five graphs; on the other three, the size of the compressed matrix differs by less than $0.002\%$. The times exclude reading the matrices and, unless stated otherwise, extraction, as in the scenario without recompression of~\cite{compr-mm-bicliques}.

\subparagraph*{Baselines for $X^2$.} We compare with three existing methods and with our own code without bicliques. All of them multiply matrices in CSR. \textbf{cuSPARSE} is the SpGEMM of the NVIDIA library~\cite{nvidia2026cusparse}; it also computes the values, which a Boolean product does not need. \textbf{ESC} is an expand--sort--compress product~\cite{bell-esc-2012}, in our implementation. \textbf{SPbLA} (Sparse Boolean Linear Algebra)~\cite{spbla} is a library for Boolean matrices on the GPU. We fixed three small problems in its public code, published the result as a fork~\cite{spbla-fork}, and proposed the changes to the authors:\footnote{\url{https://github.com/SparseLinearAlgebra/spbla/pull/21}} two fixes are for current versions of CUDA, and one is in the kernel that counts the shortest rows, which lost some nonzeros on our GPU. With the fixes, it returns the same $X^2$ as the other methods. The newer library spla~\cite{spla-lib}, by the same group, is not a baseline: on the GPU it computes the product of two matrices only at the positions given by a mask.

The fourth baseline, the \textbf{single product}, is one that we implemented to isolate the effect of the bicliques: it is our own Boolean product (\cref{sec:gpu}), called once on $X\cdot X$, with $X$ in Boolean CSR and without bicliques. Our method, $B+R$, calls the same Boolean product five times, on the compressed matrices: $SR^T$, $CR$, $CM$, $PC$ and $RR$ (\cref{sec:method}). The two use the same kernels and differ only in their input, so the difference between their times is due to the bicliques.

The three existing methods process the rows in blocks, because on most graphs the nonzeros read do not fit in memory at once. On indochina-2004, $6977$ rows are so heavy that each is a block of its own; in the cuSPARSE runs they go to ESC, which is faster there. In all methods the output is written to device memory and then discarded. We report two speedups: over the fastest of the three existing methods, and over the single product. The times are medians of $10$ runs after a warm-up for our kernels, and of $1$--$3$ runs for the others.

\subparagraph*{Baselines for $Xx$.} We compare with \textbf{cuSPARSE}, its SpMV on the CSR matrix, and with \textbf{\textsf{g-mm-repair}}~\cite{c5}, a GPU engine for grammar-compressed matrices, both in FP32. For every cuSPARSE product, ours included, we take the faster of its two CSR algorithms. The times are medians over repeated runs of $50$ products.

\subparagraph*{Correctness.} The \emph{fingerprint} of a row $i$ is a 64-bit hash (SplitMix64) of $i$ and of the sum of the hashes of its columns, so it does not depend on the order of the columns, which differs between methods. The fingerprint of a matrix is the sum of those of its nonempty rows. For every row of the output of $X^2$, on all eight graphs, we compare the number of columns and the fingerprint with those of ESC, our implementation, which removes the duplicates by sorting instead of with hash tables. All the methods, including cuSPARSE and SPbLA, whose code is not ours, also give the same $\nnz(X^2)$ and the same fingerprint of the whole $X^2$, and so does our output converted to Boolean CSR (\cref{tab:tocsr}). On the three graphs shared with~\cite{compr-mm-bicliques}, $\nnz(X^2)$ equals the value in their Table~6. For $Xx$, we use vectors of small integers so that FP32 is exact: cuSPARSE, \textsf{g-mm-repair} and the bicliques give the same output, bit for bit.

\subsection{Squaring the matrix}
\label{sec:xx}

\begin{table}[t]
\centering\footnotesize\setlength{\tabcolsep}{4.5pt}
\caption{Time of $X^2$ on the H100. The $B+R$ input is already compressed, and the output stays as bicliques plus a residual, where the bicliques may overlap; \cref{tab:tocsr} has the times with the output converted to Boolean CSR. \emph{Single product}: our Boolean product, called once on $X\cdot X$ in Boolean CSR, without bicliques. \emph{$B+R$}: the same Boolean product, called five times. \emph{Existing}: the fastest of cuSPARSE, ESC and SPbLA, which is always ESC.}
\label{tab:xx}
\begin{tabular}{@{}lrrrrrrr@{}}
\toprule
 & \multicolumn{5}{c}{time (ms)} & \multicolumn{2}{c}{speedup of $B+R$ over} \\
\cmidrule(lr){2-6}\cmidrule(l){7-8}
graph & cuSPARSE & ESC & SPbLA & single product & \ours{$B+R$} & existing & single product \\
\midrule
\input{tables/tab-xx.tex} 
\bottomrule
\end{tabular}
\end{table}

\begin{table}[t]
\centering\footnotesize\setlength{\tabcolsep}{6pt}
\caption{What $X^2$ reads and writes, with $X$ in CSR and as $B+R$. The nonzeros read include the duplicates; a row that is computed again (\cref{sec:gpu}) counts once.}
\label{tab:work}
\begin{tabular}{@{}lrrrr@{}}
\toprule
 & \multicolumn{2}{c}{nonzeros read} & \multicolumn{2}{c}{output (32-bit words)} \\
\cmidrule(lr){2-3}\cmidrule(l){4-5}
graph & CSR & \ours{$B+R$} & CSR & \ours{$B+R$} \\
\midrule
\input{tables/tab-work.tex} 
\bottomrule
\end{tabular}
\end{table}

Among the three existing methods that we tested, ESC is the fastest on every graph. Compared with it, $X^2$ on the bicliques is $36$--$2400\times$ faster on the four large web graphs, and $4.6$--$11\times$ faster on the other graphs (\cref{tab:xx}). Part of this gain comes from our kernels: even without bicliques, the single product is $2.6$--$20\times$ faster than ESC. ESC writes every nonzero read to device memory and sorts them all before it removes the duplicates, whereas our kernels drop each duplicate as soon as they read it, with the hash table of its row or, in the heavy rows, a bitvector (\cref{sec:gpu}), as other hash-based methods do~\cite{nsparse-2017,speck-2020}. We therefore measure the effect of bicliques against the single product; it depends on the graph type.

\emph{Web graphs.} On three of the four large crawls the product is $4.8$--$27\times$ faster than the single product, and $123\times$ on indochina-2004. The gain tends to grow with the number of duplicates, that is, with the nonzeros read by the CSR product for each nonzero of $X^2$: $178$ on indochina-2004, $17$ on arabic-2005, $13$ on it-2004 and $4.6$ on uk-2002. The exception is it-2004, which has fewer duplicates than arabic-2005 but a larger gain ($27\times$ against $15\times$): there, the single product spends $1.6$ times as long on each nonzero read, probably because the graph has twice as many large rows (\cref{tab:choices}). The small cnr-2000-hc takes about two milliseconds, and there the five products of the biclique algorithm (two of them for $BB$) cost more than the single product.

\emph{Software Heritage.} Here the CSR product reads only $1.005$ nonzeros for each nonzero of $X^2$, so there are almost no duplicates to avoid. The speedup of $3.7\times$ comes from the bicliques, which cut both the nonzeros read and the size of the output by more than ten times (\cref{tab:work}).

\emph{Social and wiki graphs.} The bicliques cover only $25\%$ of the edges of ljournal-2008 and $33\%$ of those of enwiki-2013, $RR$ takes most of the time, and the speedup is $1.2\times$ and $2.6\times$.

For reference, on the bicliques of the CPU extractor and without recompression, the CPU code of Araya \etal\ on one Cortex-X925 core of the GB10 machine takes $0.35$\,s on cnr-2000-hc, $24$\,s on indochina-2004 and $105$\,s on arabic-2005 (medians of $3$--$5$ runs, transpositions included), with the same $\nnz(X^2)$.

\subsection{Converting the output to Boolean CSR}
\label{sec:tocsr}
The output of the biclique product is not a CSR matrix: it is a set of bicliques plus the residual $RR$. The bicliques may overlap, with each other and with $RR$ (\cref{sec:method}), and we do not know where. The CSR methods, instead, return a Boolean matrix in CSR, with each nonzero once. To compare the same output in the same format, we convert ours to Boolean CSR, that is, we decompress it: the result has no bicliques, and we do not recompress it. The conversion is one last Boolean product. Since $B=MC$ (row $i$ of $MC$ is the union of the sets $C_b$ with $i\in S_b$), the four terms of \cref{sec:method} are
\[
X^2 \;=\; R\,R + (RM)\,C + M\,(CR) + M\,(PC) \;=\; [\,R \mid RM \mid M \mid M\,]\begin{bmatrix} R \\ C \\ CR \\ PC \end{bmatrix},
\]
the product of an $n\times(n+3q)$ matrix and an $(n+3q)\times n$ one. The biclique algorithm already gives all the blocks: $RM$ is the transpose of $SR^T$, and $CR$ and $PC$ are the outputs of $BR$ and $BB$. The last product expands every biclique into its edges and merges the four terms row by row; its hash tables drop the duplicates, wherever they come from. Its first block, $R\,R$, is the term $RR$, so we do not compute that term separately. \Cref{tab:tocsr} shows the total time, transpositions included. Even so, $X^2$ is $1.1$--$340\times$ faster than ESC. Compared with the single product, it is $1.3$--$17\times$ faster on the four large web graphs, but $1.9$--$2.8\times$ slower on the other four. Except on cnr-2000-hc, the last product takes $76$--$92\%$ of the time: it writes every nonzero of $X^2$, like the single product, whereas the biclique output is smaller.

\begin{table}[t]
\centering\footnotesize\setlength{\tabcolsep}{4.5pt}
\caption{Time of $X^2$ on the H100 when the output must be a Boolean matrix in CSR, as with the CSR methods. \emph{Existing} and \emph{single product} are those of \cref{tab:xx}. \emph{$B+R$}: output as bicliques plus a residual, as in \cref{tab:xx}. \emph{$B+R\to$ CSR}: the same, then converted to Boolean CSR; the speedups are of this column.}
\label{tab:tocsr}
\begin{tabular}{@{}lrrrrr@{}}
\toprule
 & \multicolumn{3}{c}{time (ms)} & \multicolumn{2}{c}{speedup of $B+R\to$ CSR over} \\
\cmidrule(lr){2-4}\cmidrule(l){5-6}
graph & single product & \ours{$B+R$} & \ours{$B+R\to$ CSR} & existing & single product \\
\midrule
\input{tables/tab-tocsr.tex} 
\bottomrule
\end{tabular}
\end{table}

\subsection{Where the time goes}
\label{sec:choices}

\begin{figure}[t]
\centering
\includegraphics{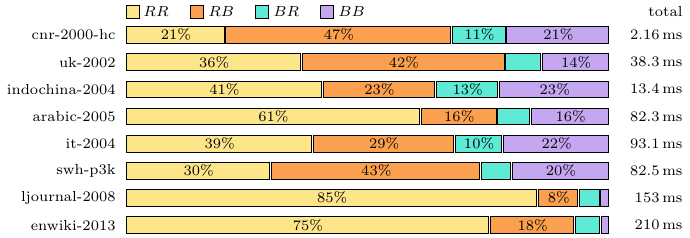}
\caption{Share of the time of $X^2$ spent in each term, on the H100. $RB$ includes the transposition of $R$ and $S$. Shares below $8\%$ have no label.}
\label{fig:time}
\end{figure}

\begin{table}[t]
\centering\footnotesize\setlength{\tabcolsep}{4pt}
\caption{Left: number of large and heavy rows (\cref{fig:pipeline}b) in the single product and in all the products of the biclique algorithm. Right: nonzeros read for $BB$ without and with the first product, which removes duplicate biclique pairs.}
\label{tab:choices}
\begin{tabular}{@{}lrrrrrrr@{}}
\toprule
 & \multicolumn{2}{c}{single product} & \multicolumn{2}{c}{\ours{$B+R$}} & \multicolumn{3}{c}{$BB$, nonzeros read} \\
\cmidrule(lr){2-3}\cmidrule(lr){4-5}\cmidrule(l){6-8}
graph & large & heavy & large & heavy & without & with & reduction \\
\midrule
\input{tables/tab-choices.tex} 
\bottomrule
\end{tabular}
\end{table}

\Cref{fig:time} splits the time by term. $RR$ is the largest on every graph except cnr-2000-hc, uk-2002 and swh-p3k, where $RB$ is; on swh-p3k, almost a quarter of the time goes to transposing $R$ and $S$.

The bicliques also leave fewer large and heavy rows (\cref{tab:choices}, left). The single product has up to $2.1$ million large rows and $48\,000$ heavy ones. A row is heavy when it reads more than $2^{19}$ nonzeros, and the lists that it reads are often alike. The bicliques keep one copy of what these lists share, so almost no row stays heavy: each graph has at most one heavy row, and the web graphs and swh-p3k have at most $42\,000$ large ones. A few large rows overflow their slices and are also computed as heavy: $157$ on ljournal-2008, $88$ on enwiki-2013, and at most $5$ on the other graphs.

The first product of $BB$ reduces the nonzeros read by $2.0$--$4.8\times$ on the web graphs and by $1.5\times$ on ljournal-2008 (\cref{tab:choices}, right). On the other two graphs, where bicliques rarely meet twice, it increases them, by $5\%$ on swh-p3k and by $21\%$ on enwiki-2013.

\subsection{Matrix--vector product}
\label{sec:spmv}

\begin{table}[t]
\centering\small\setlength{\tabcolsep}{4.5pt}
\caption{$Xx$ for one FP32 vector on the H100. The speedup is over cuSPARSE. \emph{Size}: the matrix in device memory, without vectors and temporary buffers. For CSR and $B+R$ we count indices and row pointers only, not the values, which are all equal to one; the rules of \textsf{g-mm-repair} also store a 4-byte coefficient.}
\label{tab:spmv}
\begin{tabular}{@{}lrrrrrrr@{}}
\toprule
 & \multicolumn{4}{c}{time (ms)} & \multicolumn{3}{c}{size (MB)} \\
\cmidrule(lr){2-5}\cmidrule(l){6-8}
graph & cuSPARSE & \textsf{g-mm-repair} & \ours{$B+R$} & speedup & CSR & \textsf{g-mm-repair} & \ours{$B+R$} \\
\midrule
\input{tables/tab-spmv.tex} 
\bottomrule
\end{tabular}
\end{table}

On the large web graphs and on swh-p3k, the bicliques are $2.6$--$3.8\times$ faster than cuSPARSE, and the matrix is $3.5$--$5.5\times$ smaller (\cref{tab:spmv}). The bicliques need two SpMV operations, first $z=Cx$ and then $Rx+Mz$, whereas cuSPARSE on $X$ needs only one. On the small cnr-2000-hc, where an SpMV on $X$ takes $14$ microseconds, this additional SpMV costs more time than the bicliques save, and $B+R$ is slightly slower. On the social and wiki graphs, the bicliques are only $3$--$5\%$ faster.

Against \textsf{g-mm-repair}, the bicliques are $3.4$--$6.4\times$ faster on the seven large graphs, and $10\times$ on the small cnr-2000-hc. In \cref{tab:spmv}, our matrix is $1.8$--$2.4\times$ smaller than the grammar. It is Boolean and has no values, but cuSPARSE has no Boolean SpMV: it needs an array of values for every matrix, so our two SpMV operations also store a 4-byte value, always equal to one, for each nonzero of $C$ and $[\,R\mid M\,]$. With these values, the bicliques take $0.75$--$1.09$ times the space of \textsf{g-mm-repair}. A grammar can describe nested repetitions, but it must be evaluated level by level (from $25$ to $204$ levels on these graphs), while the depth of a biclique is always one~\cite{friendly-compr-linalg-navarro}. The comparison has two limits. First, \textsf{g-mm-repair} also handles matrices with arbitrary values, not only Boolean ones. Second, on disk, \textsf{mm-repair}~\cite{mmrepair} can encode the grammar with asymmetric numeral systems (ANS)~\cite{moffat-petri-2020}, in its \emph{reans} format; it then takes $1.6$--$2.3\times$ less space than our matrix in \cref{tab:spmv}, which uses $32$-bit integers without further compression, like the \emph{re32} format of \textsf{mm-repair}.

\subsection{Extraction of the bicliques}
\label{sec:extraction}
\Cref{tab:datasets} compares the GPU extractor with the CPU one~\cite{compr-mm-bicliques,araya-code}. On the same GB10 machine, ours is $20$--$236\times$ faster than the CPU one, which uses a single thread, and takes at most $18$ seconds, whereas the other needs up to $18$ minutes; on the H100, it takes at most $2.3$ seconds. The time of the CPU extractor includes writing the bicliques to disk, which it does as it finds them. The GPU extractor also compresses more: the matrix is smaller on every graph, by $2$--$34\%$, and on six graphs out of eight $X^2$ is faster, by up to $52\%$. The exceptions are uk-2002 and swh-p3k, where it is $4\%$ and $21\%$ slower although the matrix is smaller.

A single $X^2$ on indochina-2004, arabic-2005 or it-2004 already repays the extraction on the H100, compared with the single product. On uk-2002 and enwiki-2013 it takes $3$--$4$ products, on swh-p3k $11$ and on ljournal-2008 $19$; on cnr-2000-hc the extraction never pays off, because $X^2$ is faster without the bicliques. If the output must be converted to Boolean CSR, it takes one product on indochina-2004, two on arabic-2005 and it-2004, and $12$ on uk-2002; on the other graphs the extraction never pays off. For the matrix--vector product, it takes $500$--$640$ products on the large web graphs and on swh-p3k.

\section{Related work}
\label{sec:related}
\subparagraph*{Bicliques.}
Feder and Motwani~\cite{feder-motwani-1995} compress a graph by partitioning its edges into bipartite cliques, and run graph algorithms on the compressed graph. Buehrer and Chellapilla~\cite{buehrer-chellapilla-2008} mine bicliques in web graphs and replace each of them with an extra vertex. The extractor of Hernández and Navarro~\cite{hernandez-navarro-2014} groups similar adjacency lists with MinHash and finds the bicliques in each group with a prefix tree; Araya \etal~\cite{compr-mm-bicliques} adapt its parameters to the degree distribution. Glaria \etal~\cite{glaria-2021} use cliques for undirected graphs.

\subparagraph*{Other computation-friendly formats.}
The $k^2$-tree of Brisaboa, Ladra and Navarro~\cite{k2tree-infosys} exploits the clustering of the nonzeros, and Arroyuelo, Gómez-Brandón and Navarro~\cite{rpq-k2tree-vldbj} build a Boolean matrix algebra on it. They also give a CSR/CSC version of Schoor's algorithm~\cite{schoor-1982}, which is the baseline of~\cite{compr-mm-bicliques}. The original $k^2$-tree is stored level by level; Carmona and Manzini~\cite{carmona-depth-first-2025} and Fariña \etal~\cite{navarro-cache-friendly-2026} store it in depth-first order, which is more cache-friendly and can speed up products. Arroyuelo, Cazorla and Navarro~\cite{arroyuelo2026boosting} speed up joins and matrix products on succinct representations of relations. \textsf{mm-repair}~\cite{mmrepair} compresses the matrix with RePair~\cite{repair_journal} and multiplies it by a vector in time proportional to the grammar size; \textsf{g-mm-repair}~\cite{c5} brings this product to the GPU. The format of Boldi and Vigna~\cite{webgraph}, which describes a row by its differences from a similar one, has a similar story. Francisco \etal~\cite{francisco2022friendly} show on the CPU that it also supports the matrix--vector product, with a number of operations proportional to the compressed size. On the GPU, Sha \etal~\cite{gpu_traversal_compressed_graphs} traverse graphs in a simpler format that encodes each adjacency list with intervals and gaps; they decode the lists as they visit them, saving memory but still reading every edge. The Compressed Binary Matrix format~\cite{accelerating_gnn} stores each row as its difference from a similar one, and multiplies the matrix by a dense one on the CPU.

\subparagraph*{Sparse products on the GPU.}
Many sparse matrix products follow the row-wise scheme of Gustavson~\cite{gustavson-1978}: each row of the output merges some lists of the second matrix. ESC~\cite{bell-esc-2012,dalton-2015} reads all the nonzeros first, sorts them, and removes the duplicates. Other methods merge with hash tables in the GPU's shared memory and group rows by size to choose the table~\cite{nsparse-2017,speck-2020}; SPbLA~\cite{spbla,spbla-fork} does this for Boolean matrices. Our kernels follow this second approach. Bit-GraphBLAS~\cite{bit_graphblas} stores a Boolean matrix as small blocks of bits, but its product of two matrices returns only the sum of the entries, not the matrix. The cost of every method depends on the nonzeros read, which on web graphs can be a hundred times those of the output (\cref{sec:xx}). On these graphs, our biclique product avoids most of them.

\section{Conclusions}
\label{sec:conclusions}
The product of Araya \etal\ on bicliques can run on the GPU with one routine for the Boolean product of two sparse matrices, called once for each of its five products, and the bicliques themselves can be extracted in seconds. On every graph, $X^2$ is faster than the existing methods that we tested, by more than $30$ times on the large web graphs. Part of this gain comes from the kernels; the bicliques contribute most on the large web graphs. If the output must be converted to Boolean CSR, the format of the other methods, $X^2$ is still faster than these methods on every graph, but faster than the single product only on the large web graphs.

Two directions remain open. The first is to recompress the output of $X^2$, which a fast extractor makes realistic. However, our extractor needs a CSR matrix, whereas the output of $X^2$ is a set of bicliques (which may overlap), plus a residual. The second is to run end-to-end workloads such as regular path queries (RPQs)~\cite{rpq-k2tree-vldbj}, which combine products of matrices, transitive closures and, when one end of the path is fixed, products with a vector: each output is the next input, and keeping it small matters even more. In these queries the vectors are Boolean, so the overlaps between the bicliques do not change the result. With a real vector they would: where the bicliques of $X^2$ overlap, the same element of the vector would be added more than once, so $X^2$ must be recompressed first. This does not affect our $Xx$, since the bicliques of $X$ are disjoint.

\subparagraph*{Use of AI.}
Generative AI tools assisted us in writing the code and scripts that run the experiments and extract tables and figures from the logs, and refining the text. We reviewed their output and checked the products as described in \cref{sec:setup}; we take full responsibility for it.

\bibliography{main}
\end{document}

%% file: tables/tab-datasets.tex
cnr-2000-hc & 326\,k & 3.22\,M & 41.2 & 34.4 & 0.909 & 0.0464 & 0.0305 & 2.52 & 2.16 \\
uk-2002 & 18.5\,M & 298\,M & 29.1 & 23.7 & 739 & 3.14 & 0.478 & 36.9 & 38.3 \\
indochina-2004 & 7.41\,M & 194\,M & 21.7 & 15.5 & 80.8 & 1.91 & 0.325 & 18.3 & 13.4 \\
arabic-2005 & 22.7\,M & 640\,M & 25.9 & 17.2 & 395 & 8.35 & 1.07 & 116 & 82.3 \\
it-2004 & 41.3\,M & 1.15\,G & 24.6 & 16.7 & 1\,100 & 13 & 1.75 & 151 & 93.1 \\
swh-p3k & 45.7\,M & 1.22\,G & 17.4 & 14.7 & 638 & 17.9 & 2.26 & 67.9 & 82.5 \\
ljournal-2008 & 5.36\,M & 79\,M & 86.3 & 84.6 & 152 & 4.15 & 0.584 & 156 & 153 \\
enwiki-2013 & 4.21\,M & 101\,M & 92.9 & 82.4 & 181 & 5.24 & 0.713 & 434 & 210 \\

%% file: tables/tab-xx.tex
cnr-2000-hc & 13.2 & 9.85 & 10.7 & 1.91 & 2.16 & 4.55$\times$ & 0.88$\times$ \\
uk-2002 & 1\,530 & 1\,380 & 1\,540 & 183 & 38.3 & 36.0$\times$ & 4.78$\times$ \\
indochina-2004 & 37\,700 & 32\,500 & 93\,400 & 1\,650 & 13.4 & 2\,420$\times$ & 123$\times$ \\
arabic-2005 & 63\,500 & 13\,400 & 75\,500 & 1\,270 & 82.3 & 163$\times$ & 15.4$\times$ \\
it-2004 & 69\,300 & 16\,500 & 81\,200 & 2\,510 & 93.1 & 177$\times$ & 27.0$\times$ \\
swh-p3k & 21\,900 & 885 & 1\,650 & 303 & 82.5 & 10.7$\times$ & 3.68$\times$ \\
ljournal-2008 & 778 & 742 & 1\,090 & 184 & 153 & 4.84$\times$ & 1.20$\times$ \\
enwiki-2013 & 1\,490 & 1\,400 & 2\,050 & 544 & 210 & 6.67$\times$ & 2.59$\times$ \\

%% file: tables/tab-work.tex
cnr-2000-hc & 96.1\,M & 5.87\,M & 34.5\,M & 5.29\,M \\
uk-2002 & 14.6\,G & 614\,M & 3.21\,G & 415\,M \\
indochina-2004 & 347\,G & 241\,M & 1.96\,G & 192\,M \\
arabic-2005 & 145\,G & 1.44\,G & 8.35\,G & 1.16\,G \\
it-2004 & 177\,G & 1.78\,G & 14.1\,G & 1.41\,G \\
swh-p3k & 8.65\,G & 684\,M & 8.65\,G & 814\,M \\
ljournal-2008 & 7.83\,G & 5.06\,G & 4.25\,G & 3.64\,G \\
enwiki-2013 & 14.8\,G & 6.99\,G & 11.4\,G & 5.93\,G \\

%% file: tables/tab-tocsr.tex
cnr-2000-hc & 1.91 & 2.16 & 5.3 & 1.86$\times$ & 0.36$\times$ \\
uk-2002 & 183 & 38.3 & 143 & 9.68$\times$ & 1.28$\times$ \\
indochina-2004 & 1\,650 & 13.4 & 96 & 338$\times$ & 17.2$\times$ \\
arabic-2005 & 1\,270 & 82.3 & 548 & 24.5$\times$ & 2.32$\times$ \\
it-2004 & 2\,510 & 93.1 & 1\,110 & 14.9$\times$ & 2.26$\times$ \\
swh-p3k & 303 & 82.5 & 581 & 1.52$\times$ & 0.52$\times$ \\
ljournal-2008 & 184 & 153 & 344 & 2.16$\times$ & 0.53$\times$ \\
enwiki-2013 & 544 & 210 & 1\,230 & 1.14$\times$ & 0.44$\times$ \\

%% file: tables/tab-choices.tex
cnr-2000-hc & 158 & 0 & 7 & 0 & 2.78\,M & 1.36\,M & 2.0$\times$ \\
uk-2002 & 258\,969 & 944 & 3\,248 & 0 & 374\,M & 156\,M & 2.4$\times$ \\
indochina-2004 & 145\,913 & 10\,968 & 931 & 0 & 415\,M & 86\,M & 4.8$\times$ \\
arabic-2005 & 1\,042\,422 & 29\,309 & 41\,210 & 0 & 1.66\,G & 454\,M & 3.7$\times$ \\
it-2004 & 2\,140\,622 & 47\,716 & 5\,292 & 1 & 2.19\,G & 685\,M & 3.2$\times$ \\
swh-p3k & 53\,013 & 1 & 2\,180 & 0 & 396\,M & 417\,M & 1.0$\times$ \\
ljournal-2008 & 234\,486 & 12 & 141\,114 & 1 & 120\,M & 79.9\,M & 1.5$\times$ \\
enwiki-2013 & 557\,613 & 0 & 181\,433 & 1 & 71.9\,M & 86.8\,M & 0.8$\times$ \\

%% file: tables/tab-spmv.tex
cnr-2000-hc & 0.014 & 0.157 & 0.016 & 0.92$\times$ & 14 & 12 & 6 \\
uk-2002 & 1.391 & 2.466 & 0.544 & 2.56$\times$ & 1267 & 788 & 360 \\
indochina-2004 & 0.831 & 1.406 & 0.218 & 3.81$\times$ & 806 & 325 & 152 \\
arabic-2005 & 2.761 & 3.252 & 0.782 & 3.53$\times$ & 2651 & 1143 & 539 \\
it-2004 & 4.958 & 6.008 & 1.456 & 3.41$\times$ & 4768 & 2006 & 944 \\
swh-p3k & 5.257 & 5.788 & 1.726 & 3.05$\times$ & 5057 & 2173 & 914 \\
ljournal-2008 & 0.394 & 1.508 & 0.374 & 1.05$\times$ & 338 & 536 & 291 \\
enwiki-2013 & 0.464 & 1.605 & 0.448 & 1.03$\times$ & 422 & 634 & 354 \\